\documentclass[aps,pra,twocolumn,superscriptaddress,nofootinbib,floatfix]{revtex4-2}

\usepackage{amsmath,amssymb}
\usepackage{graphicx}
\usepackage{upgreek}
\usepackage[colorlinks=true,linkcolor=blue,citecolor=blue,urlcolor=blue]{hyperref}

\newcommand{\taod}{\tau_{\mathrm{aod}}}
\newcommand{\weff}{\omega_{\mathrm{eff}}}
\newcommand{\uK}{\,\upmu\mathrm{K}}
\newcommand{\us}{\,\upmu\mathrm{s}}
\newcommand{\um}{\,\upmu\mathrm{m}}
\newcommand{\ums}{\,\upmu\mathrm{m}/\upmu\mathrm{s}}

\begin{document}

\title{Robust atom transport in optical tweezers under the acousto-optic lensing effect}

\author{Swayangdipta Bera}
\affiliation{QPerfect SAS, European Center for Quantum Sciences, 23 rue du Loess, Strasbourg, 67200, France}

\date{\today}

\begin{abstract}
In neutral-atom architectures, atoms are transported with acousto-optic deflectors (AODs) to rearrange arrays, bring qubits together 
for entangling gates and shuttle them between separate zones. Moving a tweezer requires a 
frequency chirp in the AOD, which then acts as a cylindrical lens. The trap minimum shifts along the beam during the move.
This shift excites axial oscillations of the atom and causes heating and atom loss. We design transport profiles that suppress this excitation. A convex optimization yields a smooth, forward-only 
path whose axial and transverse kicks are minimized. Then gradient-based optimal control through the 
full three-dimensional dynamics of thermal atoms refines it. For a move of about one axial trap period, the
optimized path heats the atom two orders of magnitude less than commonly used shortcut-to-adiabaticity (STA) 
and zero-jerk trajectories. 
We further design paths that are robust against trap-depth variations. For all move distances
considered, these paths keep the heating below a fixed threshold without detectable atom loss at substantially
shorter move times than STA and the zero-jerk profile.
\end{abstract}

\maketitle

\section{Introduction}

Arrays of neutral atoms in optical tweezers have become a leading platform for quantum simulation
and computation~\cite{Kaufman2021,Bernien2017,Ebadi2021}. Atom transport is central to this platform
for two reasons. First, single atoms load into the tweezers stochastically~\cite{Schlosser2001}, so
that defect-free arrays must be assembled by a rearrangement step that moves each atom to its target
site~\cite{Barredo2016,Endres2016}. This step is typically performed with tweezers steered by
acousto-optic deflectors (AODs)~\cite{Barredo2016,Endres2016,OhlDeMello2019,Schymik2020,Tian2023}
and has now been extended to arrays of more than a thousand
sites~\cite{Norcia2024,gyger2024continuous,Chiu2025,lim2026defect}. Second, recent quantum-computing
architectures divide the array into separate zones for entangling gates, storage and mid-circuit
measurement, so that atoms are transported repeatedly during a
computation~\cite{Bluvstein2022,Bluvstein2024,Zhang2025}. Since transport typically takes much longer than the gates,
it directly limits the cycle time of such processors.

\begin{figure}[t]
  \includegraphics[width=\columnwidth]{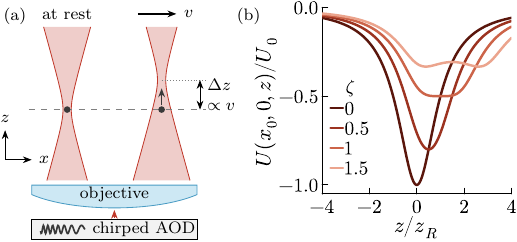}
  \caption{Lensing effect in AOD transport. (a) Moving a tweezer requires chirping the AOD drive
  frequency, which makes the AOD a cylindrical lens. The focus of a tweezer moving with velocity
  $v$ (right) is shifted along the beam, relative to that of a tweezer at rest (left),
  and makes the tweezer astigmatic. The atom (grey dot) is pulled along the beam towards the shifted
  trap minimum. (b) Potential along the beam axis for increasing speed, expressed by the
  dimensionless focus shift $\zeta$. The trap minimum moves along the beam and it becomes
  shallower and softer. At $\zeta=1$ the minimum is flat, and for $\zeta>1$ the trap splits into
  two minima, which sets an upper limit on the transport speed.}
  \label{fig:setup}
\end{figure}

Shortcuts to adiabaticity (STA) provide a general framework for fast transport without motional
excitation~\cite{GueryOdelin2019}. In STA transport, the trap trajectory is obtained by inverse engineering
from a prescribed atom trajectory, so that the atom ends at rest in a harmonic trap for any move
time~\cite{Torrontegui2011}, and this method has been demonstrated experimentally~\cite{Hwang2025}. These protocols have since been made robust to errors in the trap
frequency~\cite{GueryOdelinMuga2014} and extended to anharmonic traps~\cite{Zhang2015nonharm,Zhang2016anharm}.
Beyond such analytic profiles, optimal control has been applied to transport in tweezers. It has provided protocols for
thermal ensembles~\cite{Pagano2024,Morandi2025}, for transport combined with the transfer
between tweezers~\cite{Cicali2025} and for motional-state-preserving transport that is robust to
depth noise~\cite{Wang2026}.

However, when the drive frequency of the AOD is chirped, the finite acoustic velocity across the optical aperture makes the AOD 
act as a cylindrical lens whose power scales with the chirp rate~\cite{Guo2025}. The tweezer becomes
astigmatic, and its focus moves along the beam axis while the atom is transported along an axis orthogonal to it
[Fig.~\ref{fig:setup}(a)]. Because this focus shift is proportional to the trap velocity, every
change of the velocity kicks the atom along the beam axis and leaves it axially excited. 
Zhang \textit{et al.}~\cite{Zhang2025} identified this acousto-optic lensing as the dominant transport loss
mechanism in their processor and reduced this loss with a parametric zero-jerk trajectory.
Manetsch \textit{et al.}~\cite{Manetsch2025} found that the transport speed in an array of $6100$
atomic qubits is strongly constrained by this effect. Several hardware solutions
have been proposed to mitigate this lensing effect. A pair of AODs with counter-propagating sound waves cancels
it~\cite{Friedman2000}, and additional AODs can compensate for the resulting focus shift~\cite{Lu2026,Guo2025}.
Alternatively, moving diagonally with crossed AODs turns the cylindrical lens into a spherical
one, which improves the transport fidelity~\cite{Manetsch2025}.

In this work, we counteract the lensing effect solely by designing the transport trajectory, without
additional optical components. The paper is organized as follows. Section~\ref{sec:model} 
introduces the lensed tweezer, derives the
axial kick and shows that no forward-only move shorter than half an effective axial period can avoid
it in the linear model. Section~\ref{sec:methods} describes the construction of the paths, first by a convex optimization
in the linear model and then by gradient-based optimal control through the full dynamics.
Section~\ref{sec:results} compares the resulting paths with STA transport and the zero-jerk
trajectory, first at the nominal trap depth (Sec.~\ref{sec:nominal}) and then for paths made robust to
a $\pm10\%$ trap-depth error (Sec.~\ref{sec:robust}). Section~\ref{sec:conclusion} summarizes the results
and discusses their implications for subsequent operations.

\section{Model}
\label{sec:model}

\subsection{Chirp-induced acousto-optic lensing}
\label{sec:lensing}

An AOD driven at frequency $f$ deflects light of wavelength $\lambda$ by the angle
$\theta=\lambda f/v_s$, where $v_s$ is the acoustic velocity~\cite{Romer2014}. To move the tweezer, the drive frequency is swept at a rate
$\alpha=df/dt$. Because the sound wave needs a finite time to cross the optical aperture, the
acoustic frequency at any instant varies linearly across the beam. Since the deflection angle is
proportional to the local frequency, it varies linearly across the beam as well, and the AOD acts as a
cylindrical lens along the chirp axis
\cite{Lu2026,Guo2025,Picard2026}. In the tweezer plane, this lens
shifts the focus along the beam axis, perpendicular to the direction of motion, as shown in 
Fig.~\ref{fig:setup}(a). For a tweezer moving with
velocity $v$, the shift is~\cite{Zhang2025,Lu2026,Guo2025,Manetsch2025}
\begin{equation}
  \frac{\Delta z}{z_R} = \frac{v\,\taod}{w_0}, \qquad \taod=\frac{w_{\mathrm{aod}}}{v_s},
  \label{eq:lens}
\end{equation}
where $w_0$ and $z_R=\pi w_0^2/\lambda$ are the waist and Rayleigh length of the tweezer, and
$w_{\mathrm{aod}}$ is the $1/e^2$ beam radius in the AOD. The lensing time $\taod$ is the time the sound takes to cross this radius. 
We assume that the lens follows the instantaneous chirp rate, so that the focus shift follows the
instantaneous tweezer velocity. Higher-order aberrations caused by a changing
chirp rate~\cite{Lu2026} are neglected. Since only the $x$-focus is displaced, the lensed tweezer
becomes astigmatic with the potential~\cite{Manetsch2025,Guo2025}
\begin{equation}
  U(x,y,z) = -U_0\,\frac{w_0^2}{w_x w_y}\,
  e^{-2(x-x_0)^2/w_x^2-2y^2/w_y^2},
  \label{eq:pot}
\end{equation}
where $x_0(t)$ is the trap position, $v=\dot x_0$, $w_x=w_0\sqrt{1+(z-\Delta z)^2/z_R^2}$ and
$w_y=w_0\sqrt{1+z^2/z_R^2}$. Introducing the dimensionless focus shift $\zeta=\Delta z/2z_R=v\taod/2w_0$,
we plot the potential along the beam axis in Fig.~\ref{fig:setup}(b). As $\zeta$ increases, the trap
becomes shallower and softer, which weakens the axial confinement. For $\zeta>1$ it splits into a
double well, which sets an upper speed $v_{\mathrm{split}}=2w_0/\taod$. Below this speed, the
trap minimum lies at $z_c(t)=\Delta z/2=\kappa\,v(t)$, with $\kappa=\taod z_R/2w_0$, so that it follows
the trap velocity along the beam and returns to $z=0$ when the trap stops.

\subsection{Lensing kick and speed limit}
\label{sec:kick}

Along the beam axis, the atom behaves as a harmonic oscillator whose equilibrium position follows the
displaced trap minimum $z_c(t)=\kappa v(t)$. For an axial trap frequency $\omega$, the equation of
motion is
\begin{equation}
  \ddot z=-\omega^2\big(z-z_c(t)\big)=-\omega^2z+\omega^2\kappa\,v(t).
\end{equation}
For an atom initially at rest, the energy
transferred by this drive is~\cite{LandauMechanics}
\begin{equation}
  \Delta E_z = \frac{m}{2}\,\omega^4\kappa^2\,|F(\omega)|^2,
  \qquad
  F(\omega)=\int_0^T v(t)\,e^{-i\omega t}\,dt ,
  \label{eq:kick}
\end{equation}
where $m$ is the atomic mass and $T$ is the move time. The kick is thus set by the Fourier component of
the trap velocity at the axial frequency at which the atom oscillates~\cite{Couvert2008,GueryOdelinMuga2014}.
For our parameters, the axial frequency is about five times lower than the radial trap frequency $\omega_r$
(Sec.~\ref{sec:params}). A path that suppresses the radial excitation thus does not, in general, suppress
the axial one.

This kick cannot be avoided simply by moving fast. In a short move, $\omega T\ll1$, the phase factor
is close to one, so $F\approx\int_0^Tv\,dt=d$, and the kick,
$\frac m2\omega_z^4\kappa^2d^2\approx3.3$\,mK, exceeds the trap depth of 1\,mK considered here
(Sec.~\ref{sec:params}). The kick vanishes instead for a path whose velocity spectrum has a zero [Eq.~\eqref{eq:kick}]
at the frequency at
which the atom actually oscillates. This is the design principle of this work.
The relevant frequency lies below $\omega_z$ because the lens and the anharmonicity soften the
axial trap during the move as described in Sec.~\ref{sec:lensing}. We call it the effective axial frequency
$\weff$. Since $\weff$ depends on the path and is not known in advance, our design
(Sec.~\ref{sec:methods}) suppresses the spectrum over the whole band of possible frequencies, and
$\weff$ is then identified as the spectral zero $\omega_F$ of the optimized path (Sec.~\ref{sec:nominal}). Such a zero, however, does not exist for arbitrarily short moves. For a forward-only path, $v(t)\geq0$,
the imaginary part $\mathrm{Im}\,F(\weff)=-\int_0^Tv(t)\sin(\weff t)\,dt$ is strictly non-zero whenever
$\weff T\leq\pi$. In the linear model, a kick-free move therefore
requires
\begin{equation}
  T\geq\frac{\pi}{\weff},
  \label{eq:bound}
\end{equation}
i.e.\ at least half of an effective axial period.

\section{Methods}
\label{sec:methods}

\subsection{Trajectory optimization}
\label{sec:opt}

The design principle of Sec.~\ref{sec:kick} requires a smooth, forward-only path whose velocity
spectrum vanishes at $\weff$. We construct such paths in two steps. First, a convex design in the
linear model gives a smooth path without any assumption on its shape. This path is expressed in a
smooth path basis. Second, it is refined by gradient-based optimization through the full dynamics in
the astigmatic tweezer [Eq.~\eqref{eq:pot}].

\paragraph{Convex design.}
In the frame moving with the trap, the transverse coordinate $\eta=x-x_0$ obeys
$\ddot\eta=-\omega_x^2\eta-\ddot x_0$, where $\omega_x$ is the transverse frequency of the lensed trap.
The trap acceleration thus acts as a drive that increases the transverse energy of an atom initially at
rest by~\cite{LandauMechanics}
\begin{equation}
  \Delta E_x=\frac m2\,\omega_x^2|F(\omega_x)|^2.
  \label{eq:transverse}
\end{equation}
On a time grid with step $\Delta t$, we therefore minimize the following cost function 
over the trap velocities $v_i$
\begin{equation}
  \begin{aligned}
  \Phi={}&\big\langle\omega^4\kappa^2|F(\omega)|^2\big\rangle_{[0.75,1]\,\omega_z}
      +\big\langle\omega^2|F(\omega)|^2\big\rangle_{[0.5,1]\,\omega_r}\\
     &+\mu\sum_i\frac{(v_{i+1}-2v_i+v_{i-1})^2}{\Delta t^3},
  \end{aligned}
  \label{eq:design}
\end{equation}
subject to $0\leq v_i\leq v_{\mathrm{split}}-0.05\ums$, $\sum_iv_i\Delta t=d$ and zero velocity and
acceleration at both ends. The first two terms average the axial and transverse energies over
frequency bands that contain the effective trap frequencies during the move, and the last term favors the smoothest path.

\paragraph{Path parametrization.}
The refinement requires a parametrization in which every path satisfies the constraints. We write the
trap velocity as
\begin{equation}
  \begin{aligned}
  v(t)&=d\,\frac{u(s)^2}{\int_0^Tu^2dt},\qquad s=\frac tT,\\
  u(s)&=\sum_{k=1}^{16}b_k\sin k\pi s .
  \end{aligned}
  \label{eq:basis}
\end{equation}
For any coefficients $b_k$ the trap moves forward only, $v\geq0$, travels exactly the distance $d$,
and starts and stops smoothly. The convex design is mapped onto this basis by a linear least-squares
fit.

\paragraph{Refinement.}
Starting from these coefficients, we optimize the path through the full three-dimensional dynamics
in the astigmatic potential of Eq.~\eqref{eq:pot}, with the parameters of Sec.~\ref{sec:params}. Each atom of a fixed training set contributes the cost
\begin{equation}
  c=\big[\min(E,0)-E_0\big]/k_B ,
  \label{eq:cost}
\end{equation}
where $E_0$ and $E$ are the initial and final energies in the static trap,
measured from the escape threshold. An atom with $E\geq0$ is therefore counted as lost. We minimize the mean of $c$ over the training set as
the objective. The training set
consists of $2000$ atoms drawn randomly from the thermal distribution at $10\uK$. Exact gradients are obtained by
forward-mode automatic differentiation through the numerical integration of the equations of motion,
and the objective is
minimized with L-BFGS~\cite{LiuNocedal1989}. All reported numbers in the results (Sec.~\ref{sec:results})
are evaluated on $5000$ independent test atoms. The energy increases are means over the surviving atoms, 
with their standard errors shown as error bars in the figures and quoted in the text where relevant.

\subsection{Parameters for simulation}
\label{sec:params}

For our simulation we consider a $^{87}$Rb atom in an optical tweezer with trap depth
$U_0=k_B\times1$\,mK, waist $w_0=1\um$ and wavelength $\lambda=850$\,nm. The corresponding Rayleigh
length is $z_R=3.70\um$, and the radial and axial trap frequencies are $\omega_r=\sqrt{4U_0/mw_0^2}=2\pi\times98.5$\,kHz and
$\omega_z=\sqrt{2U_0/mz_R^2}=2\pi\times18.8$\,kHz~\cite{Grimm2000}. 
We use the AOD parameters of Ref.~\cite{Guo2025}, a beam of $4$\,mm
diameter and $v_s=650$ m/s, which give $\taod=3.08\us$ and the splitting speed
$v_{\mathrm{split}}=0.65\ums$. All designed paths move forward only, start and stop with
zero velocity and acceleration and stay below $v_{\mathrm{split}}$, so that the trap remains a
single well. We compare our optimized path with two commonly used profiles, STA
transport~\cite{Hwang2025} and the zero-jerk trajectory~\cite{Zhang2025}. For a move of distance $d$, with
$s=t/T$, their trap positions are
\begin{align}
  x_0^{\mathrm{STA}}(t)&=x_a(t)+\frac{\ddot x_a(t)}{\omega_r^2},
  \label{eq:sta}\\
  x_a(t)&=d\,\big(10s^3-15s^4+6s^5\big),
  \nonumber\\
  x_0^{\mathrm{ZJ}}(t)&=d\,\big(\tfrac52s^2-\tfrac52s^4+s^5\big).
  \label{eq:zj}
\end{align}
The STA path is inverse engineered for the radial trap~\cite{Torrontegui2011}. The atom follows the
trajectory $x_a(t)$, which starts and ends at rest, and the trap leads it by $\ddot x_a/\omega_r^2$. This path
leaves no radial excitation for any $T$, but it does not account for the axial lensing. The zero-jerk
trajectory is the member of the polynomial family of Ref.~\cite{Zhang2025} whose jerk vanishes at both
ends. Its acceleration, however, does not vanish there, so the trap starts and stops with an
acceleration step of magnitude $5d/T^2$.

\section{Results}
\label{sec:results}

\subsection{Optimization at the nominal trap depth}
\label{sec:nominal}

\begin{figure}[t]
  \includegraphics[width=\columnwidth]{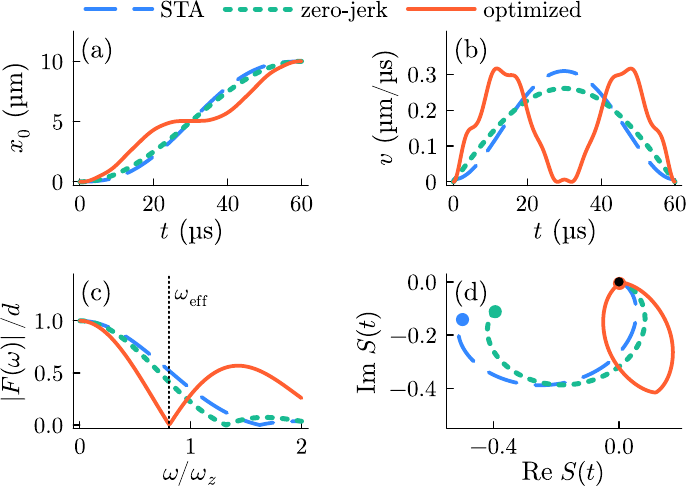}
  \caption{Transport paths for a $10\um$ move in $60\us$: STA (blue, dashed), the zero-jerk
  trajectory (green, dotted) and the optimized path (orange, solid).
  (a) Trap position and (b) trap velocity versus time. The velocity of the optimized path consists
  of two lobes separated by a momentary stop, similar to the two-impulse commands used for vibration
  reduction in classical control. (c) Magnitude of the velocity spectrum. The narrow zero of
  the optimized path defines the effective axial frequency (dotted line), while the zeros of STA and
  of the zero-jerk trajectory lie near $1.6\,\omega_z$ and $1.3\,\omega_z$. (d) Running sum at this
  effective frequency in the complex plane, from the origin (black dot)
  to its final value (colored dots). STA and the zero-jerk trajectory end far
  from the origin, whereas the optimized path returns close to it.}
  \label{fig:mechanism}
\end{figure}

We first optimize the path for a $10\um$ move with move time $T=60\us$ at the nominal depth $U_0$.
Figures~\ref{fig:mechanism}(a) and (b) show its position and velocity together with those of STA and
the zero-jerk trajectory. Whereas the velocities of STA and the zero-jerk profile have a single
maximum at the middle of the move, the velocity of the optimized path consists of two lobes whose
centers are $33\us$ apart, equal to $\pi/\weff$. This two-lobe structure resembles the zero-vibration
input shaper, which suppresses residual vibrations in mechanical systems~\cite{Singer1990}. This shaper consists of two positive impulses half
an oscillation period apart and leaves an undamped oscillator at rest.

The velocity spectra in Fig.~\ref{fig:mechanism}(c) show how the two lobes suppress the kick. The
optimized path has a narrow spectral zero inside the band of possible axial frequencies, at
$\weff=0.81\,\omega_z$, where $|F(\weff)|/d=0.006$. The spectral zeros of STA and the zero-jerk
trajectory, in contrast, lie near $1.6\,\omega_z$ and $1.3\,\omega_z$ with $|F(\weff)|/d=0.52$ and $0.41$, respectively. 
The running sum
$S(t)=d^{-1}\int_0^tv(t')\,e^{-i\weff t'}dt'$ in Fig.~\ref{fig:mechanism}(d) shows how this
cancellation builds up during the move. For the optimized
path, $S$ moves away from the origin (black dot) during the first lobe and returns to it during the
second, whereas for STA and the zero-jerk trajectory it ends far from the origin. Consequently, the
energy increase falls from $385\pm1\uK$ for STA and $300\pm1\uK$ for the zero-jerk trajectory to
$2.8\pm0.1\uK$ for the optimized path, and no atom is lost on any of the three paths.

\begin{figure}[t]
  \includegraphics[width=\columnwidth]{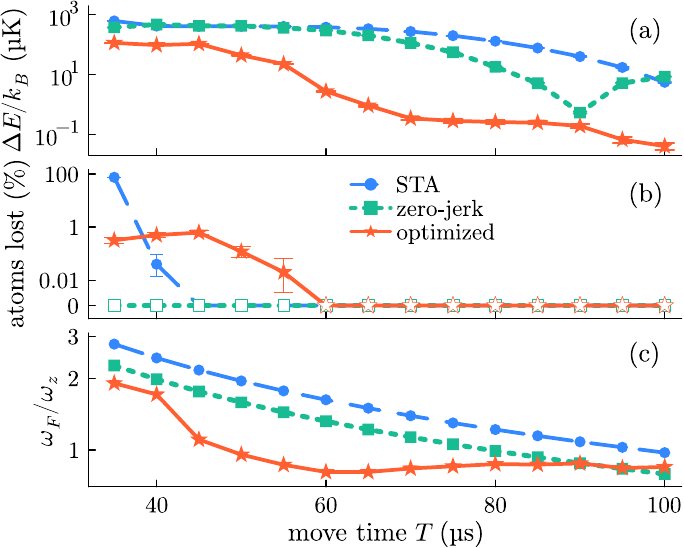}
  \caption{Transport versus move time $T$ for a $10\um$ move with STA, the zero-jerk trajectory and
  the optimized paths. (a) Mean energy increase per surviving atom. (b) Fraction of the $5000$ test
  atoms lost; open symbols at the bottom mark moves in which no atom is lost. For $T\geq60\us$ all
  paths transport every atom, whereas for shorter moves the optimized paths lose $0.02$--$0.6\%$ of
  the atoms and STA up to $75\%$ at $35\us$; the zero-jerk trajectory loses none.
  (c) Spectral zero $\omega_F$ versus move time. For the optimized paths, $\omega_F$ drops below $\omega_z$ from $50\us$ on
  and settles from $60\us$ on at the frequency at which the atom oscillates during the move. For the zero-jerk
  trajectory, $\omega_F$ decreases only gradually with $T$ and reaches this frequency at $90\us$, where its energy
  increase falls as well. The spectral zero of STA stays above this frequency up to $100\us$. Error bars
  denote the standard error of the mean in (a) and the $68\%$ Clopper--Pearson interval in (b).}
  \label{fig:speed}
\end{figure}

Figure~\ref{fig:speed} extends this comparison to move times between $35$ and $100\us$; panels (a)
and (b) show the energy increase and the fraction of lost atoms. For
$T\geq60\us$ the optimized paths transport every atom without loss and heat it by less than $3\uK$, decreasing to
below $0.35\uK$ from $70\us$ on. In the same range, STA and the zero-jerk trajectory heat the atom by
more than $100\uK$ up to $80$ and $70\us$, respectively. For shorter moves between $35$ and $50\us$, the
optimized paths still reduce the heating to $44$--$115\uK$, a factor of $4$--$9$ below STA and $3$--$10$
below the zero-jerk trajectory, at the cost of a loss probability of $0.1$--$0.6\%$. In this regime the
zero-jerk trajectory transports all atoms, while STA is lossless only from $45\us$ on and loses $75\%$ of the
atoms at $35\us$.

Figure~\ref{fig:speed}(c) explains these results in terms of the spectral zero $\omega_F$, defined as
the lowest frequency at which $|F(\omega)|$ has a minimum. For the optimized paths between $60$ and
$90\us$, $\omega_F$ stays at $0.81$--$0.88\,\omega_z$. This is the effective axial frequency $\weff$ of
Sec.~\ref{sec:kick} at which the kick is cancelled. An independent estimate supports this identification.
The time average of the instantaneous axial frequency along the path, including the softening by the
lens and the anharmonic shift, agrees with $\omega_F$ within $5\%$ in this range. For STA and the zero-jerk trajectory, in contrast,
$\omega_F$ decreases as $1/T$ and reaches $\weff$ only for slow moves. The spectral zero of the zero-jerk
trajectory crosses $\weff$ at $90\us$ and thereby produces the narrow minimum of its energy increase
($0.5\uK$) at this move time. For moves shorter than one axial period ($2\pi/\omega_z=53\us$), the
spectral zero of the optimized paths shifts above $\weff$ and reaches $1.9\,\omega_z$ at $35\us$. The
kick is then reduced but no longer cancelled. The bound of Eq.~\eqref{eq:bound} is not reached in practice
because the path must also start and stop smoothly and remain below $v_{\mathrm{split}}$. It must
moreover avoid high speeds, at which the lens strongly softens the axial trap and the transverse kick
grows.

\subsection{Robust trajectories}
\label{sec:robust}

The cancellation found in Sec.~\ref{sec:nominal} relies on a narrow spectral zero
[Fig.~\ref{fig:mechanism}(c)] placed at the effective frequency of a known trap depth. In
experiments, however, the trap depth can fluctuate from shot to shot and varies with the drive
frequency through the diffraction efficiency of the AOD. We therefore consider an unknown static
depth error of up to $\pm10\%$ and design trajectories that are robust over this range. 
The optimization procedure is
detailed in Appendix~\ref{app:opt}.

\begin{figure}[t]
  \includegraphics[width=\columnwidth]{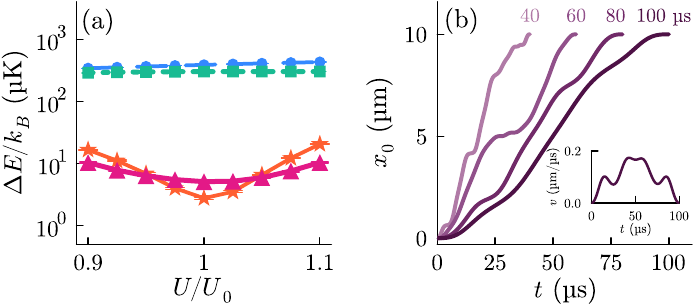}
  \caption{Robust trajectories for a $\pm10\%$ trap-depth error. (a) Energy increase versus the actual trap
  depth $U$ at $T=60\us$ for STA (blue, dashed, circles), the zero-jerk trajectory (green, dotted, squares), the optimized path (orange, solid, stars) and the
  robust path (magenta, thick, triangles). STA and the zero-jerk trajectory heat the atom by several hundred microkelvin at every depth. The optimized path,
  designed for the nominal depth $U_0$, heats the atom least at $U_0$, but its energy increase rises
  steeply on either side. The robust path halves the worst-case energy increase of the optimized path. Error bars denote the standard
  error of the mean and are mostly smaller than the symbols. (b) Robust paths for different move times.
  Depending on the move time, the motion is divided into two parts for shorter moves or three
  parts for longer moves, similar to the zero-vibration and zero-vibration-and-derivative input
  shapers of classical vibration control, respectively. Inset: trap velocity of the $100\us$ move,
  showing the three parts.}
  \label{fig:robust}
\end{figure}

Figure~\ref{fig:robust}(a) shows how the energy increase at $60\us$ depends on the depth variations.
STA and the zero-jerk trajectory heat the atom by $340$--$428\uK$ and $288$--$301\uK$ over the whole
range. In contrast, the energy increase of the optimized path ($2.8\uK$ at $U_0$) rises steeply on either
side, by factors of $6.0$ and $7.4$ at $0.9$ and $1.1\,U_0$. The robust
path removes this sensitivity. Its energy increase at $U_0$ is higher ($5.1\uK$), but its worst case at the edges of
the range, $10.4\pm0.2\uK$, is half that of the optimized path ($20.4\pm0.3\uK$).

The robust paths themselves are shown in Fig.~\ref{fig:robust}(b). From $60\us$ on, their peak speed is
$0.17$--$0.32\ums$, at most half of $v_{\mathrm{split}}$. At $60$--$70\us$ the trap slows down near the
middle of the move, coming momentarily to rest at $60\us$, so that the velocity splits into two parts
whose kicks cancel. For longer moves the velocity instead has two minima, located near $T/4$ and
$3T/4$ from $85\us$ on, which divide the motion into three parts whose centers are about half an
effective axial period apart. This three-part structure qualitatively resembles the robust input shaper of
vibration control, in which three impulses spread over one oscillation period cancel the residual
oscillation also to first order in a frequency error~\cite{Singer1990}. As an example, the inset of
Fig.~\ref{fig:robust}(b) shows the velocity profile of the robust path for $T=100\us$.

\begin{figure}[t]
  \includegraphics[width=\columnwidth]{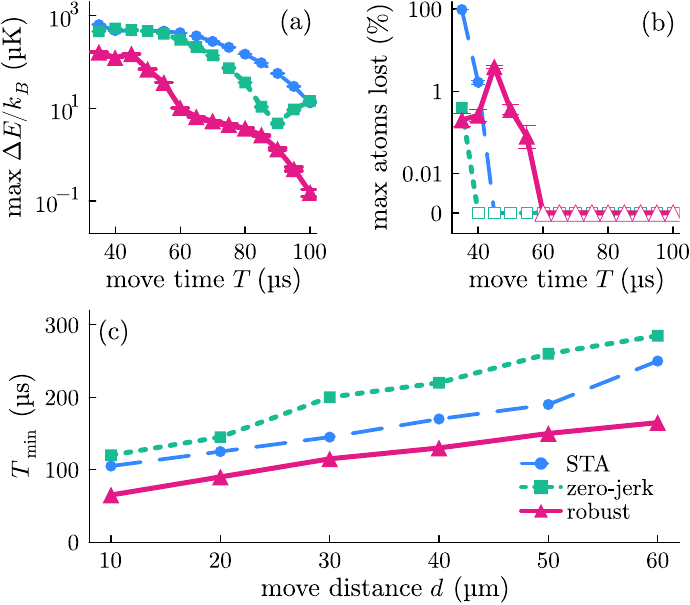}
  \caption{Performance of different paths over a $\pm10\%$ trap-depth error. Each path is
  evaluated across the depth range, and the worst value is shown. (a) Worst-case energy increase and
  (b) atom loss probability versus move time for a $10\um$ move; open symbols at the bottom
  mark moves in which no atom is lost at any depth. The robust paths heat the atom least at every move time and lose no atom from $60\us$ on; for
  shorter moves their lower energy increase comes at the cost of some atom loss. Error bars are as in
  Fig.~\ref{fig:speed}, at the worst depth. (c) Shortest move time $T_{\mathrm{min}}$ versus move
  distance, defined as the move time from which the worst-case energy increase stays below $10\uK$
  without atom loss for all longer moves. Re-optimized for each distance and move time, the robust
  paths reach this criterion sooner than STA and the zero-jerk trajectory at every distance.}
  \label{fig:worst}
\end{figure}

Figures~\ref{fig:worst}(a) and~\ref{fig:worst}(b) show the
worst-case energy increase and atom loss over the depth range for different move times. From $60\us$ on, the
robust paths transport every atom at every depth, and their worst-case energy increase falls from
$10.4\uK$ at $60\us$ to $0.15\uK$ at $100\us$. At $100\us$, the worst-case energy increase of
STA and the zero-jerk trajectory still exceeds $10\uK$ and is $86$ and $95$ times higher, respectively,
than that of the robust path. For shorter moves the robust paths trade a small loss for a much lower energy
increase. At $50$ and $55\us$ they heat the atom $7$--$13$ times less than STA and $7$--$11$ times
less than the zero-jerk trajectory, with a worst-case loss of up to $0.4\%$, whereas both reference
paths transport every atom. Between $35$ and $45\us$ the worst-case loss of the robust paths rises to
$0.2$--$4\%$.

Figure~\ref{fig:worst}(c) extends the comparison to move distances between $10$ and $60\um$. 
As a figure of
merit we use the shortest move time $T_{\mathrm{min}}$ from which the worst-case
energy increase stays below $10\uK$ with no atom lost at every longer move time. Here, no atom lost
means that none of the $5000$ test atoms is lost at any of the nine depths, which bounds the loss
probability per depth to below $6\times10^{-4}$ at $95\%$ confidence. Requiring the criterion at every longer move time excludes isolated
move times, such as $90$ and $95\us$ for the zero-jerk trajectory, at which the criterion is met only
because a spectral zero happens to lie near $\weff$. Re-optimized at each distance and move time, the
robust paths reach the criterion $1.3$--$1.6$ times sooner than STA and $1.6$--$1.8$ times sooner than
the zero-jerk trajectory at every distance considered in this work.

\section{Conclusion and outlook}
\label{sec:conclusion}

In this work, we have designed transport paths that minimize the heating caused by acousto-optic
lensing, including paths that are robust against trap-depth errors. The lens gives the atom a resonant
axial kick, which vanishes when the velocity spectrum of the path has a zero at the effective axial
frequency. A convex design in the linear model provides smooth paths with suppressed kicks, and
gradient-based optimal control through the full dynamics places the spectral zero at the frequency at
which the atom actually oscillates. From about one axial period on, the optimized paths heat the atom
up to two orders of magnitude less than STA and the zero-jerk trajectory, and the robust paths
transport every atom over the whole depth range. For all move distances considered, the robust paths
reach the heating criterion at substantially shorter move times than both reference profiles. The
trajectories require no additional optical components and can be programmed on existing waveform
generators.

We have characterized each path by the energy increase and the atom loss in a single move. 
Unless the atom is cooled again, it
retains its excess motional energy throughout all subsequent operations, which has
several consequences. For example, the energy increases of successive moves accumulate. During a quantum
computation in a zoned architecture, an atom undergoes many moves, so that
a smaller energy increase per move reduces the number of cooling cycles required. A higher motional energy also reduces the fidelity of subsequent 
Rydberg gates~\cite{Levine2018}, because it
increases the velocity and position spreads of the atom. The velocity spread $\sigma_v\propto\sqrt E$ causes a random Doppler
detuning of the Rydberg excitation which leads to dephasing~\cite{deLeseleuc2018}. The position
spread causes shot-to-shot fluctuations of the interatomic distance, which make the Rydberg
interaction fluctuate as well~\cite{barredo_spin_exchange}. The robust
paths keep the energy increase at the microkelvin level over a $\pm10\%$ variation of the trap depth,
which can reduce the number of intermediate cooling steps in repeated transport.

\begin{acknowledgments}
The author thanks Guido Masella for a careful reading of the manuscript and for helpful suggestions
and discussions. The large language model Claude Opus 5.5 (Anthropic) was used for code generation
and for assistance in writing the manuscript. All code, results and text were verified by the author,
who takes full responsibility for the content of this work.
\end{acknowledgments}

\appendix

\section{Optimization details}
\label{app:opt}

\textit{Convex design.} Each of the two band averages in Eq.~\eqref{eq:design} uses $25$ equally
spaced frequencies, and $F(\omega)$ is evaluated on the time grid by the trapezoidal rule. The sum of
the two band averages is a quadratic form in the $v_i$. We normalize it by its largest diagonal
element and weight the curvature term relative to this normalized sum by $\mu=10\us^3$, with
velocities in $\upmu$m$/\upmu$s and $\Delta t$ in $\upmu$s. The resulting quadratic program has a
unique solution. We solve it with the alternating-direction method of multipliers until the primal
and dual residuals fall below $10^{-9}$, with at most $4\times10^4$ iterations. Finally, the solution
is clipped to the bounds and rescaled to the exact distance $d$.

\textit{Objective and penalty.} In Eq.~\eqref{eq:cost}, the minimum is smoothed over $1\%$ of the
depth by $\min(E,0)\to-\epsilon\ln(1+e^{-E/\epsilon})$ with $\epsilon=0.01\,U$. In this way, atoms
near the escape threshold also contribute to the gradient. The speed penalty is
$10^3\langle\mathrm{softplus}[(v-v_{\mathrm{split}}+0.05\ums)/0.02\ums]\rangle_t$ in $\upmu$K, where
$\mathrm{softplus}(x)=\ln(1+e^x)$ and $\langle\cdot\rangle_t$ denotes the average over the
integration grid. For the paths from $55\us$ on, the peak speed is at most $0.43\ums$, and at most
$0.32\ums$ from $60\us$ on. The penalty therefore stays below $0.01\uK$ for these paths. At
$35$--$50\us$, in contrast, the paths run close to the speed limit with peak speeds up to
$0.59\ums$, and the penalty contributes $1$--$11\uK$.

\textit{Robust objective.} The worst case over the trap depths $U_j$ is approximated by the soft
maximum $J=\chi^{-1}\ln\big[K^{-1}\sum_j e^{\chi J_j}\big]$ over $K$ depths with sharpness $\chi$.
Each $J_j$ is the mean cost~\eqref{eq:cost} of the same training atoms in a trap of depth $U_j$. The
optimization starts from the widened convex design and proceeds in two stages. The first stage uses
$\chi=0.1/\upmu$K and the three depths $0.9$, $1$ and $1.1\,U_0$. The second stage uses
$\chi=1/\upmu$K and the five depths $0.9$, $0.95$, $1$, $1.05$ and $1.1\,U_0$.

\textit{Gradients and minimization.} The optimization variables are the coefficients $a_k$, defined
by $b_1=1+0.1\,a_1$ and $b_k=0.1\,a_k$ for $k\geq2$. The choice $a=0$ thus corresponds to the
bell-shaped velocity $v\propto\sin^2\pi s$. The equations of motion are integrated with the
velocity-Verlet method with a time step of $20$\,ns. The gradients with respect to $a_k$ are computed
exactly by forward-mode automatic differentiation~\cite{Revels2016} through this integration.
They agree with finite differences to a relative accuracy of $2\times10^{-6}$. The objective is
minimized with L-BFGS~\cite{LiuNocedal1989,Mogensen2018} until the gradient norm falls below
$10^{-6}$. The number of iterations is limited to $400$ for the nominal optimization and to
$2\times200$ for the two-stage robust optimization. Training and test atoms are drawn with fixed
random seeds.

\textit{Distance scan.} For Fig.~\ref{fig:worst}(c), the robust paths are optimized with a
$50$\,ns time step and $1000$ training atoms, namely $500$ thermal atoms and their mirror images.
They are evaluated with the same settings as all other results. At each distance, the first move
time is optimized from the widened convex design with both stages. Every further move time starts
from a path already optimized at a nearby move time and uses only the five-depth stage, with
$\chi=1/\upmu$K and at most $150$ iterations. For the robust paths, STA and the zero-jerk trajectory
alike, $T_{\mathrm{min}}$ is the move time from which on every move time passes the criterion. To
determine it, the move time is scanned in steps of $5\us$ up to at least $60\us$ beyond the last
failing move time.

\textit{Evaluation.} All reported numbers are evaluated on $5000$ fresh atoms, which are independent
of the training set. The evaluation uses either the nominal depth $U_0$ or nine depths from $0.900$
to $1.100\,U_0$ in steps of $0.025\,U_0$. All paths, including STA and the zero-jerk trajectory, are
evaluated with the same model, test atoms and depths. The worst case consists of the largest energy
increase and the largest loss over these depths. These two maxima may occur at different depths. For
each atom, the initial and final energies are recorded.

\bibliography{refs}

\end{document}